\documentclass[11 pt]{article} \textheight=22true cm
\usepackage{graphicx}
\usepackage{subfigure}
\usepackage{amsmath}
\usepackage{bm}
\usepackage{cite}
\usepackage{color}
\usepackage[colorlinks]{hyperref}
\begin{document}

\begin{center}
{\Large\bf Electromagnetic field in plasma Cosmology with a cosmological constant}\\[8 mm]
D. Panigrahi\footnote{Netaji Nagar Day College, Kolkata 700092, INDIA and also Relativity and Cosmology Research Centre,
Jadavpur University, Kolkata - 700032, India , e-mail:
dibyendupanigrahi@yahoo.co.in }
  and S. Chatterjee\footnote{New Alipore College (Retd.),
Kolkata  700053 and also Relativity and Cosmology Research Centre, Jadavpur University,
Kolkata - 700032, India,
e-mail : chat\_ sujit1@yahoo.com} \\[6mm]

\end{center}

\begin{abstract}
We investigate electromagnetic-wave propagation in a plasma
within an exponentially expanding, spatially flat
Friedmann--Robertson--Walker (FRW) universe with a positive
cosmological constant $\Lambda$. Employing the well-known $(3+1)$
formalism, the linearised electromagnetic-wave equation
is solved exactly using Hankel functions. The electric-field
amplitude in the adopted formulation decays as $a^{-3}(t)$,
while the instantaneous frequency redshifts as $a^{-1}(t)$.
The propagation characteristics reveal a finite limiting
comoving distance and a constant proper cosmological event
horizon. The dispersion relation, dielectric function, and
phase and group velocities are subsequently investigated
in the presence of plasma. Both velocities remain constant
in the ultrarelativistic regime, whereas in the nonrelativistic
regime, the phase velocity decreases and the group velocity
increases towards the speed of light within the local
dispersion approximation. Interestingly, their product
remains equal to $c^2$. These results demonstrate the
influence of accelerated cosmic expansion on the dielectric
response and propagation characteristics of electromagnetic
waves in a plasma environment.
\end{abstract}
~~~~~~~KEYWORDS : cosmology;  plasma; ADM formalism

~~~PACS :   04.20, 04.50 +h
%\bigskip
\section{Introduction}
Plasma is one of the most abundant states of matter in the
Universe and plays a fundamental role in astrophysical and
cosmological phenomena. However, the nonlinear nature of
Einstein's field equations and the equations governing plasma
dynamics makes it difficult to obtain exact analytical solutions.
Linearised approximations therefore provide a useful framework
for investigating plasma electrodynamics in curved spacetime.

\noindent   The early Universe consists  of a highly relativistic plasma
and subsequently underwent a transition from radiation
domination to matter domination \cite{bb}. The role of primordial plasma in cosmic structure formation
and its potential as a probe of spacetime geometry have
been investigated by Pisin Chen \textit{et al.}~\cite{prl}
and G. F. Smoot~\cite{smoot}. Observational evidences for cosmic
magnetic fields \cite{Kronberg,giovanni}, their generation
and amplification through dynamo mechanism \cite{beck,barrow},
and their influence on the background geometry and cosmic
microwave background radiation \cite{zeldovich} further
motivate the study of electromagnetic phenomena in an
expanding Universe.

\noindent Holcomb and Tajima \cite{Hol} developed a linearised
description of relativistic electron--positron plasma
in a radiation-dominated universe using the $(3+1)$
formalism and demonstrated that the frequencies of the
basic plasma modes redshift in the same manner as those
of free photons. Their subsequent investigations considered
magnetised and unmagnetised plasmas in a matter-dominated
universe \cite{Holc}. Banerjee \textit{et al.}~\cite{absc} extended this analysis to more
general cosmological backgrounds and examined the dependence
of electric-field evolution and frequency redshift on cosmic
expansion. Subsequently, the present authors~\cite{dp}
generalised the analysis to higher-dimensional spacetimes.
Dettmann \textit{et al.}~\cite{det} investigated
plasma electrodynamics in a spatially flat Robertson--Walker
spacetime using a kinetic-theory approach within the
$(3+1)$ formalism.

\noindent The observed accelerated expansion of the Universe can be
described by a positive cosmological constant $\Lambda$.
A spatially flat FRW universe dominated by $\Lambda$
evolves exponentially, providing a suitable cosmological
background for investigating electromagnetic-wave propagation
under accelerated expansion.

\noindent In recent years, considerable attention has been devoted to
electromagnetic and plasma phenomena in expanding cosmological
backgrounds. Berlok~\cite{ber} obtained analytical
solutions for hydromagnetic waves and examined their evolution
in different cosmological models. Kleidis \textit{et al.}~\cite{kle}
investigated the interaction between gravitational and
magnetohydrodynamic waves in an anisotropic cosmological plasma,
while Asenjo~\cite{ase} obtained exact electromagnetic
plasma-wave solutions in a cosmological-constant-dominated
universe and explored the distinct propagation characteristics
of cold and hot plasmas using a covariant magnetofluid formalism.
Adhikari \textit{et al.}~\cite{adh} obtained exact force-free
electromagnetic configurations in FRW spacetime. Subsequently,
Asenjo~\cite{ase1} extended the investigation of electromagnetic
plasma waves to Big Bounce and Big Crunch cosmologies.
More recently, Bravo \textit{et al.}~\cite{bra} employed the
$(3+1)$ decomposition to investigate the cosmological dynamo
equation and the evolution of primordial magnetic fields
in a perturbed FRW background.

\noindent Despite these developments, the cosmological evolution of
the dielectric response and propagation velocities in
different thermal regimes of plasma, together with the
causal aspects of electromagnetic-wave propagation under
accelerated cosmic expansion, warrants further investigation.
These considerations provide the motivation for the present work.
Following the approach of Holcomb and Tajima and Dettmann
et al.~\cite{Hol,det}, we investigate electromagnetic-field
evolution and transverse wave propagation in a spatially flat,
homogeneous and isotropic FRW universe dominated by a positive
cosmological constant $\Lambda$. The cosmological constant
is interpreted as an effective vacuum-energy contribution,
since its associated energy--momentum tensor is proportional
to the metric tensor and satisfies the equation of state
$p_{\Lambda}=-\rho_{\Lambda }c^2$, characteristic of a
Lorentz-invariant vacuum. The negative pressure associated
with this vacuum energy drives the accelerated expansion
of the Universe. In the present investigation, the plasma
is treated as a test medium whose gravitational backreaction
is neglected, while its electromagnetic response is retained. Consequently,
the background spacetime is described by the de Sitter
solution with an exponentially expanding scale
factor~\cite{ase},
\begin{equation}\label{eq:eq1a}
a(t)=e^{\beta t},
\end{equation}
where $\beta^2=\Lambda c^2/3$. Employing the linearised $(3+1)$ formalism, exact solutions
of the source-free electromagnetic-wave equation are obtained
using Hankel functions. The evolution of the electric-field
amplitude, cosmological frequency redshift and causal aspects
of electromagnetic-wave propagation are examined. Subsequently,
the dispersion relation, dielectric function, and phase and
group velocities are investigated in the presence of plasma,
with particular emphasis on their contrasting evolutionary
behaviour in the ultrarelativistic and nonrelativistic regimes.

\noindent The paper is organised as follows. In Section 2, the $(3+1)$ decomposition of the Einstein--Maxwell
and electrodynamical equations is presented. The adopted
cosmological background and the corresponding linearised
equations are described in Section 3. Section 4 is devoted
to obtaining exact electromagnetic-wave solutions and
examining their propagation characteristics, with particular
emphasis on the cosmological event horizon. In Section 5,
the dispersion relation, dielectric function, and phase and
group velocities are investigated in different plasma regimes.
Finally, the principal findings and their physical implications
are summarised in Section 6.

\section{ The Field Equations and its integrals}
The $(3+1)$ decomposition of general relativity, formulated
by Arnowitt, Deser and Misner (ADM)~\cite{adm}, provides
a natural framework for studying the evolution of physical
fields in curved spacetime. Originally developed in the
context of the Hamiltonian formulation of general relativity,
the ADM formalism has found extensive applications in
numerical relativity, gravitational quantisation and
relativistic plasma physics.

\noindent In the study of plasma dynamics in curved spacetime, it is
convenient to decompose the electromagnetic field tensor
$F^{\mu\nu}$ into its electric and magnetic components,
$\bm{E}$ and $\bm{B}$, as measured by observers normal to
the spatial hypersurfaces. This decomposition allows the
electromagnetic and plasma equations to be expressed in
a form closely analogous to their counterparts in flat
spacetime, while explicitly incorporating the effects
of the background geometry.

\noindent         Since the $(3+1)$ formalism has been extensively discussed
and employed in the literature~\cite{Hol,Holc,Zha},
we briefly outline its salient features relevant to
electromagnetic-field evolutions and plasma dynamics in
a spatially flat FRW universe undergoing exponential
expansion driven by a positive cosmological constant
$\Lambda$.

\noindent In the $(3+1)$ formalism, fiducial observers (FIDOs) are
introduced, whose four-velocity field $n^\mu$ is normal to
the spatial hypersurfaces of constant cosmic time. In the
FRW spacetime considered here, these observers are comoving
with the cosmological background and remain at fixed spatial
coordinates. It is well known that for a rotation-free
spacetime, such as the one under consideration,

\begin{equation}\label{eq:eq1}
n_{i;j}= \sigma_{ij} + \frac{1}{3} ~ \theta \gamma_{ij} - a_{i}
n_{j}
\end{equation}
$(i,j = 1,2,3,......d)$ where $\sigma_{ij}$ is the shear of the
Eulerian world lines given by
\begin{equation}\label{eq:eq2}
\sigma_{ij} \equiv \frac{1}{2} \left( n_{i;\mu}\gamma_{j}^{\mu} +
n_{j;\mu}\gamma_{i}^{\mu} \right) - \frac{1}{3} ~\theta\gamma_{ij}
\end{equation}
Here $\gamma_{ij}$ is $3$-metric spatial tensors
\begin{equation}\label{eq:eq3}
a^{i} = n_{;j}^{i} n^{j}
\end{equation}
and
\begin{equation}\label{eq:eq4}
\theta = n_{i}^{i} ( = - K )
\end{equation}
are the usual acceleration and expansion scalars and $K$ is the
trace of the extrinsic curvature, $K_{;i}^{i}$. For our metric we take the ( 3+1) dimensional FRW
space time as

\begin{equation}\label{eq:eq5}
ds^{2} = dt^{2} - a^{2} \left( dx^{2} + dy^{2} + dz^{2} \right)
\end{equation}
where $a \equiv a(t)$ is the scale function. For this particular
metric two relevant quantities $\alpha = \frac{d\tau}{dt}$ ( the
lapse function - the rate of change of fiducial proper time to
that of universal time ) and also the shift vector $\delta$ (
signifying how much spatial co-ordinates are shifted as one moves
from one hypersurface to the other ) naturally reduce to $\alpha =
1$ and $\delta = 0$. Now the extrinsic curvature scalar defined as
\begin{equation}\label{eq:eq7}
K = - \theta = - 3\frac{\dot{a}}{a} = - 3 \beta.
\end{equation}
We finally write down the Maxwell's equations \cite{mac},
\cite{thor}, \cite{eva} (see Mcdonald \textit{et al} for $(3+1)$ split as

\begin{eqnarray}
  \nabla\cdot\bm{E} &=&4\pi\rho_{e}  \label{eq:eq8}\\
  \nabla\cdot\bm{B} &=& 0  \label{eq:eq9}\\
  \frac{\partial \bm{E}}{\partial t} &=& K\bm{E} + ca^{-1} \nabla \times \bm{B} - 4\pi \bm{J}   \label{eq:eq10}\\
  \frac{\partial \bm{B}}{\partial t} &=& K \bm{B} - ca^{-1} \nabla \times \bm{E}  \label{eq:eq11}\\
  \frac{\partial \rho_{e}}{\partial t} &=& K \rho_{e} - \nabla\cdot\bm{J} ~ \textrm{(charge ~ conservation)} \label{eq:eq12}
\end{eqnarray}
where $\rho_e$ is the charge density measured by FIDO's (fiducial observers)
and finally the particle equation of motion in $(3+1)$ dimensional as
\begin{equation}\label{eq:eq13}
\frac{Da^{2}\bm{p}}{D\tau} =  a^{2}q \left(\bm{E} + a \frac{\bm{v}}{c}\times \bm{B} \right)
\end{equation}
or

\begin{equation}\label{eq:eq14}
\frac{D \bm{p}}{D\tau} = \frac{2}{3}K\bm{p} + q \left(\bm{E} + a
\frac{\bm{v}}{c}\times \bm{B} \right)
\end{equation}
where
\begin{equation}\label{eq:eq15}
\frac{D}{D\tau} = \frac{1}{\alpha} \left(\partial_{t} + \bm{v}.\nabla
\right)
\end{equation}
is the convective derivative and the $3$-momentum
\begin{equation}\label{eq:eq16}
\bm{p}= m_{e}\Gamma \bm{v}
\end{equation}
where $m_{e} $ is the rest mass, $\Gamma$ is the Lorentz boost factor $\left[= \left(1 - \frac{v^2}{c^2} \right)^{-\frac{1}{2}} \right]$, and $\bm{v}$ is
the 3-velocity. We thus see that for the simple metric given by Eq. ~\eqref{eq:eq5}
the decomposed ($ 3+1$)-dimensional Maxwell equations
closely mimic the flat space counterparts with some additional
inputs from curved geometry (e.g., a and K terms).

\noindent  Here $\nabla.$ and $\nabla\times$ are the ordinary Minkowskian
 divergence and curl in Cartesian co-ordinates. In what follows we
shall consider, for simplicity, the small amplitude linear theory
such that the convective derivative simply reduces to ordinary
derivative, $\frac{d}{dt}$.

\section{ Electromagnetic Waves in Vacuum }
With the set of equations split to ($3 + 1$) formalism we are
now in a position to attempt applications in varied plasma
phenomena. To start with we discuss briefly the propagation of an
electromagnetic wave in free space in the expanding back ground.
Using Eqs~\eqref{eq:eq9} to  \eqref{eq:eq11} we get via $\nabla. \bm{E}= 0$ (for vacuum) the
wave equation as
\begin{equation}\label{eq:eq17}
a^{2}\ddot{\bm{E}} + 7 a\dot{a}\dot{\bm{E}} + \left(9\dot{a}^{2}+
    3 a\ddot{a}\right)\bm{E} = c^{2}\nabla^{2}\bm{E}
\end{equation}
Assuming separation of variables in electric field
\begin{equation}\label{eq:eq18}
 \bm{E} (\textbf{x},t ) = \bm{E}_{t}\bm{E}_{r}
\end{equation}
we finally get

\begin{equation}\label{eq:eq19}
\ddot{\bm{E}_{t}}+ 7 \frac{\dot{a}}{a}\dot{\bm{E}_{t}} +
    \left[3\left(\frac{\ddot{a}}{a}+ 3\frac{\dot{a}^{2}}{a^{2}}\right)
    + \frac{k_{i}^{2}c^{2}}{a^{2}}\right]\bm{E}_{t}= 0
\end{equation}
which, through Eq.~\eqref{eq:eq1a} finally reduces to

\begin{equation}\label{eq:eq20}
\ddot{\bm{E}_{t}} + 7 \beta \dot{\bm{E}_{t}} + \left[ 12 \beta^2 + k_{i}^{2}c^{2}e^{-2 \beta t}\right]\bm{E}_{t} = 0
\end{equation}
Here, $k_i$ is a separation constant associated with an initial fiducial time $t_i$. As will be shown later, $k_i$ can also be identified with the three-dimensional wave vector, while the subscript $i$ denotes its value at the initial time.

\noindent The wave equation governing the evolution of the temporal
component of the electric field is given by
\begin{equation}\label{eq:eq21}
\ddot{\bm{E}}_t+7\beta\dot{\bm{E}}_t+
\left[12\beta^2+k_i^2c^2e^{-2\beta t}\right]\bm{E}_t=0.
\end{equation}
To obtain an exact solution of Eq.~(\ref{eq:eq21}),
we introduce the transformation
\begin{equation}\label{eq:eq22}
\bm{E}_t=e^{-\frac{7}{2}\beta t}\bm{F}(\alpha),
\qquad
\alpha =\frac{k_ic}{\beta}e^{-\beta t}.
\end{equation}
Consequently, Eq.~(\ref{eq:eq21}) reduces to
\begin{equation}\label{eq:eq23}
\alpha^2\frac{d^2\bm{F}}{d \alpha^2} + \alpha\frac{d\bm{F}}{d \alpha}+\left(\alpha^2-\frac{1}{4}\right)\bm{F}=0,
\end{equation}
which is the standard Bessel differential equation of order
$\frac{1}{2}$. The general solution may, therefore, be expressed
in terms of Hankel functions as
\begin{equation}\label{eq:eq24}
\bm{E}_t=e^{-\frac{7}{2}\beta t} \left[ \bm{C}_1H_{1/2}^{(1)}(\alpha) +\bm{C}_2H_{1/2}^{(2)}(\alpha)\right],
\end{equation}
where $\bm{C}_1$ and $\bm{C}_2$ are arbitrary constant vectors.
The Hankel functions of order $\frac{1}{2}$ admit the exact representations
\begin{equation}\label{eq:eq25}
H_{1/2}^{(1)}(\alpha)=-i\sqrt{\frac{2}{\pi x}}e^{i\alpha},
\qquad
H_{1/2}^{(2)}(\alpha)=i\sqrt{\frac{2}{\pi x}}e^{-i\alpha}.
\end{equation}
Selecting the Hankel function of the second kind, in accordance
with the adopted phase convention, and restoring the spatial
dependence, the electromagnetic wave solution is obtained as

\begin{equation}\label{eq:eq26}
\bm{E}=\hat{e}E_0 e^{-3\beta t}
\exp\left[i\left(
\bm{k}_i\cdot\bm{r}
-\frac{k_ic}{\beta}e^{-\beta t}
\right)\right],
\end{equation}
where $E_0$ is an arbitrary constant amplitude, $\hat{e}$
denotes the unit polarisation vector of the wave, and
$k_ic=\omega_i$.

\begin{figure}[t]
    \centering
    % Subfigure 1
    \subfigure[\small\emph{Evolution of the electric-field amplitude.}]{
        \includegraphics[width=6 cm]{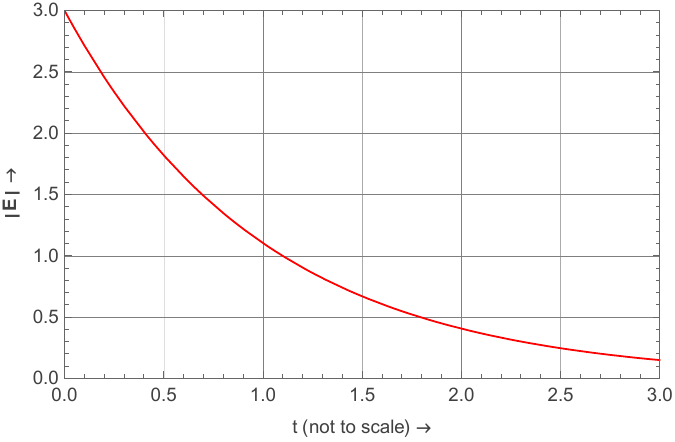}
        \label{et}
    }
    ~~~
    % Subfigure 2
    \subfigure[\small\emph{Evolution of the angular frequency.}]{
        \includegraphics[width=6 cm]{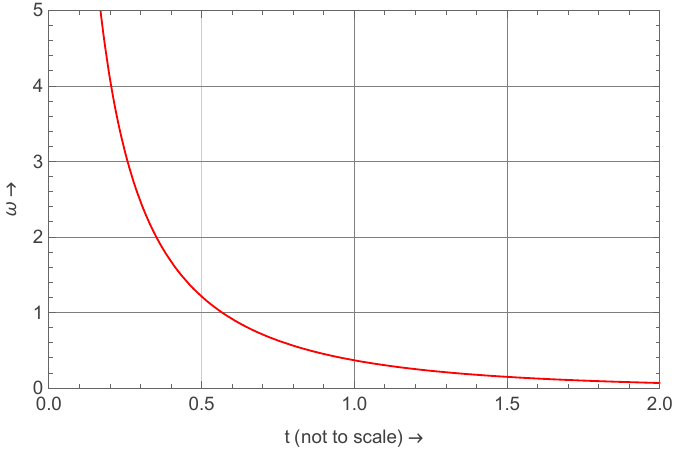}
        \label{wt}
    }
    \caption[\small Optional caption for list of figures]{
        \small\emph{Temporal evolution of (a) the electric-field
amplitude $|\bm{E}|\propto a^{-3}(t)$ and (b) the angular
frequency $\omega\propto a^{-1}(t)$ in an exponentially
expanding FRW universe.}
    }
    \label{ewt}
\end{figure}
Owing to the spatial homogeneity of the background space-time,
the spatial dependence of the electromagnetic wave retains
the plane-wave form $\exp(i\bm{k}_i\cdot\bm{r})$, as in
special relativity, with $\bm{k}_i$ representing the constant
comoving wave vector. It is evident from Eq.~\eqref{eq:eq26} that the amplitude
of the electric field decreases as
$|\bm{E}|\propto e^{-3\beta t}=a^{-3}(t)$. This behaviour, illustrated in
Fig.~\ref{et}, reflects the dilution of the electric field
variable due to cosmic expansion through the geometrical
contribution associated with the extrinsic curvature $K$
[Eq.~\eqref{eq:eq7}] in the $(3+1)$ formulation.

\noindent The instantaneous angular frequency is obtained by
differentiating the temporal phase w.r.t.  as
\begin{equation}\label{eq:eq27}
\left(\frac{\omega_i}{\beta}e^{-\beta t}\right)=\omega_i e^{-\beta t}=\frac{\omega_i}{a(t)}.
\end{equation}
Similarly, the physical wave number is given by
\begin{equation}\label{eq:eq28}
k(t)=\frac{k_i}{a(t)}=k_i e^{-\beta t}.
\end{equation}
Thus, both the angular frequency and the physical wave number
decrease exponentially with cosmic time. The inverse
dependence of the frequency on the scale factor corresponds
to the usual cosmological redshift of electromagnetic waves,
as illustrated in Fig.~\ref{wt}.

\noindent The positive cosmological constant $\Lambda$ governs the
rates of electric-field attenuation and cosmological frequency
redshift through the expansion parameter $\beta$. A larger
value of $\Lambda$ enhances the cosmic expansion rate, leading
to a more rapid decrease in both the electric-field amplitude
and the wave frequency. In this context, it is worth mentioning that Holcomb and
Tajima~\cite{Hol} considered a radiation-dominated universe
with a scale factor $a(t)\propto t^{1/2}$, whereas
Banerjee et al.~\cite{absc} considered a more general
power-law expansion, $a(t)\propto t^n$. They obtained
$\omega(t)\propto t^{-1/2}$ and $\omega(t)\propto t^{-n}$,
respectively. In the present model, characterised by an
exponential expansion, $a(t)=e^{\beta t}$, the angular
frequency evolves as $\omega(t)\propto e^{-\beta t}$.
Despite the different expansion histories, all these
results exhibit the same cosmological redshift relation,
$\omega(t)\propto a^{-1}(t)$. This inverse scale-factor
dependence of the wave frequency was also established
by the present authors~\cite{dp} in an earlier investigation
of electromagnetic-wave propagation in $(d+1)$-dimensional
FRW spacetime.

\noindent Having obtained the exact electromagnetic wave solution,
we now investigate the distance travelled by the wave and
the evolution of the corresponding proper radius in the
exponentially expanding universe.

\subsection{Proper radius and its physical significance}
The characteristic surface of the electromagnetic wave is
determined by imposing the constant-phase condition. In
particular, the zero-phase $(\Phi = 0)$ characteristic corresponding
to Eq.~\eqref{eq:eq26} is given by
\begin{equation}\label{eq:eq29}
\bm{k}_i\cdot\bm{r}
-\frac{k_ic}{\beta}e^{-\beta t}=0.
\end{equation}
Writing $\bm{k}_i=k_i\hat{k}$, we obtain the proper distance associated with the zero-phase
characteristic along $\hat{k}$ is given by
\begin{equation}\label{eq:eq31}
R_{\Phi=0}(t)=a(t)\hat{k}\cdot\bm{r}
=\frac{c}{\beta},
\end{equation}
which remains constant throughout the cosmological evolution. The comoving distance travelled by an electromagnetic wave
during the time interval from $t=0$ to $t$ and the corresponding
proper radius of an outgoing spherical wavefront are,
respectively, given by
\begin{eqnarray}
L(t)&=&\int_0^t\frac{c\,dt'}{a(t')}
=\frac{c}{\beta}\left(1-e^{-\beta t}\right),\label{eq:eq32}\\
R(t)&=&a(t)L(t)
=\frac{c}{\beta}\left(e^{\beta t}-1\right).\label{eq:eq33}
\end{eqnarray}
At the initial stage of propagation ($\beta t\ll 1$),
these expressions reduce to

\begin{eqnarray}
L(t)&\simeq&ct-\frac{1}{2}c\beta t^2+\cdots,\label{eq:eq34}\\
R(t)&\simeq&ct+\frac{1}{2}c\beta t^2+\cdots. \label{eq:eq35}
\end{eqnarray}
To leading order, both expressions reproduce the
special-relativistic result, $L(t)\simeq R(t)\simeq ct$,
whereas the higher-order terms represent corrections due
to cosmic expansion. The Minkowski spacetime result is
recovered exactly in the limit $\Lambda\rightarrow 0$
at fixed $t$.

\noindent At sufficiently late times ($\beta t\gg 1$), we obtain
\begin{equation}\label{eq:eq36}
L(t)\simeq\frac{c}{\beta},\qquad
R(t)\simeq\frac{c}{\beta}e^{\beta t}.
\end{equation}
Thus, the comoving distance approaches a finite limiting
value, whereas the proper radius increases exponentially.
The rate of change of the proper radius is given by
\begin{equation}\label{eq:eq37}
\frac{dR}{dt}=c+\beta R=c+HR,
\end{equation}
where $H=\beta$ is the Hubble parameter. The first term
represents the local propagation of the electromagnetic wave,
while the second arises from cosmic expansion. Although
$dR/dt>c$ for $t>0$, this does not violate special relativity,
since the locally measured propagation speed remains $c$.

\noindent Of particular interest is the proper radius of the
cosmological event horizon, given by
\begin{equation}\label{eq:eq38}
R_{\rm eh}(t)=a(t)\int_t^\infty\frac{c\,dt'}{a(t')}
=\frac{c}{\beta}=\sqrt{\frac{3}{\Lambda}}.
\end{equation}

\begin{figure}[bt]
\centering
\includegraphics[width=0.43\textwidth]{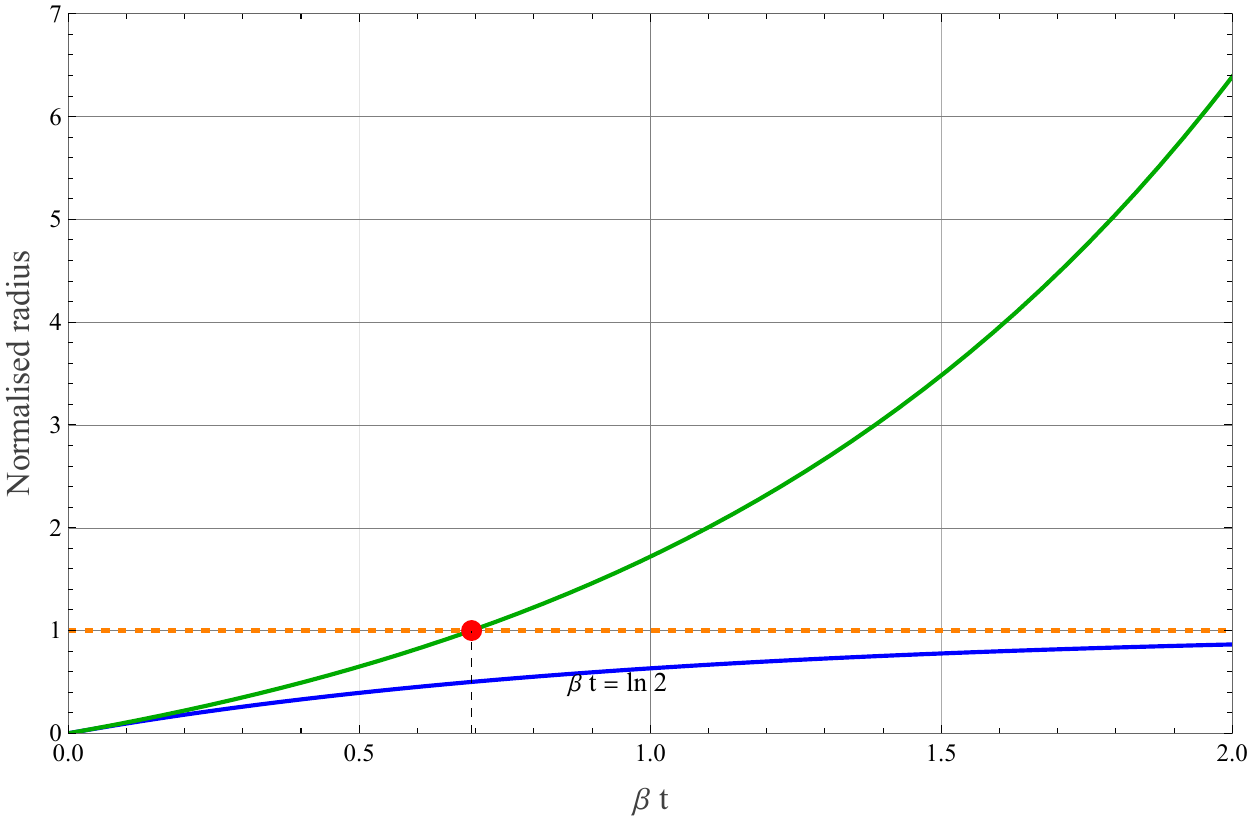}
\caption{ \small\emph{ Evolution of the normalised comoving propagation
distance $\beta L/c$, proper propagation radius $\beta R/c$,
and cosmological event horizon $\beta R_{\rm eh}/c$
as functions of the dimensionless time $\beta t$.
The proper propagation radius crosses the event horizon
at $\beta t=\ln 2$, while the comoving distance
asymptotically approaches unity.}}
\label{bt}
\end{figure}
Interestingly, the expression given by Eq.~\eqref{eq:eq38}
coincides with that given by Eq.~\eqref{eq:eq31}, indicating
that the zero-phase characteristic along $\hat{k}$
corresponds to an ingoing radial null trajectory on the
cosmological event horizon of the observer at the origin. In this case, the inward
propagation of the electromagnetic wave at speed $c$ is
exactly counterbalanced by the expansion of the background
spacetime, i.e.,
\begin{equation}
\frac{dR_{\Phi=0}}{dt}=\beta R_{\Phi=0}-c=0.
\end{equation}
Consequently, although the wave propagates locally towards
the observer, its proper distance from the observer remains
constant.

\noindent In contrast, for an outgoing wavefront, both local wave
propagation and cosmic expansion contribute to the increase
in its proper radius. From Eqs.~\eqref{eq:eq33} and
\eqref{eq:eq38}, the epoch at which the outgoing wavefront
crosses the cosmological event horizon is obtained as
\begin{equation}\label{eq:eq39}
t_c=\frac{\ln 2}{\beta}
=\sqrt{\frac{3}{\Lambda c^2}}\ln 2.
\end{equation}
Any light signal emitted from the wavefront towards the
origin at or after this epoch cannot reach the observer
within any finite interval of cosmic time. Thus, the cosmological event
horizon does not constitute a physical barrier to
electromagnetic-wave propagation but rather represents
a causal boundary arising from the accelerated expansion
of the background spacetime.

\noindent As evident from the Fig~\ref{bt}, the comoving distance asymptotically approaches
a finite limiting value, whereas the proper propagation
radius increases exponentially and crosses the constant
proper event horizon at $\beta t=\ln 2$. These contrasting
evolutionary behaviours demonstrate that the positive
cosmological constant plays a significant role in determining
the global propagation characteristics of electromagnetic
waves and the causal structure of spacetime, without
modifying the locally measured speed of light.

\subsection{ Electrostatic Oscillation}
In this section we shall very briefly consider an
electromagnetic wave in a 2-component plasma. For simplicity we
assume a small amplitude wave such that, $ \bm{v} \times \bm{B}=0$ because
it is of second order in perturbed quantities.  This, in turn,
allows us to neglect the motion of ions. Skipping intermediate
mathematical steps for space we get via Eqs~\eqref{eq:eq14}, \eqref{eq:eq16} and \eqref{eq:eq26}
for our metric Eq.~\eqref{eq:eq5}, the driven oscillatory component of the transverse momentum is
obtained as
\begin{equation}\label{eq:eq40}
\bm{p}_T = -\frac{iq}{\omega_i}e^{\beta t}\bm{E}_T.
\end{equation}
Here, the homogeneous momentum contribution has been neglected,
since we are interested in the oscillatory response of the
plasma to the electromagnetic field.

\noindent Using Eqs.~\eqref{eq:eq16} and \eqref{eq:eq40}, the
transverse velocity of the charged particle is obtained as
given by
\begin{equation}\label{eq:eq41}
\bm{v}_T =\frac{\bm{p}_T}{m_e \Gamma}
=-\frac{iq}{m_e \Gamma \omega_i}
e^{\beta t}\bm{E}_T,
\end{equation}

\noindent For an electron--positron plasma with equal background number
densities
\begin{equation}\label{eq:eq41a}
 n_0(t)=n_i e^{-3\beta t},
\end{equation}
 assuming conservation of the particle number, the transverse current density is given by
\begin{equation}\label{eq:eq42}
\bm{J}_T =\sum_s q_s n_s\bm{v}_{Ts},
\end{equation}
where the subscript $s$ denotes the particle species,
and the summation is taken over electrons and positrons.
Since the induced current density of each species is
proportional to the square of its charge, the electron
and positron contributions are additive.Thus, we obtain
\begin{equation}\label{eq:eq43}
\bm{J}_T =-\frac{2in_0e^2}{m_e \Gamma \omega_i}
e^{\beta t}\bm{E}_T.
\end{equation}
Using Eq.~\eqref{eq:eq10}, we obtain the simplified expression
\begin{equation}\label{eq:eq45}
(\bm{\nabla}\times\bm{B})_T
=\frac{i\omega_i}{c}
\left[
1-\frac{8\pi n_0e^2}{\mu\Gamma \omega_i^2}
e^{2\beta t}
\right]\bm{E}_T.
\end{equation}

Introducing the transverse plasma frequency, in Gaussian units, as
\begin{equation}\label{eq:eq46}
\omega_{pT}^2(t)
=\frac{8\pi n_0(t)e^2}{m_e \Gamma(t)},
\end{equation}
we obtain
\begin{equation}\label{eq:eq47}
(\bm{\nabla}\times\bm{B})_T
=\frac{i\omega_i}{c}\epsilon(\omega)\bm{E}_T.
\end{equation}
where
\begin{equation}\label{eq:eq48}
\epsilon(\omega)
=1-\frac{\omega_{pT}^2(t)}{\omega_i^2}e^{2\beta t} =1-\frac{\omega_{pT}^2(t)}{\omega^2(t)}.
\end{equation}
Here, $\epsilon(\omega,t)$ denotes the dielectric function
of the plasma, with the subscript $T$ in $\omega_{pT}$
indicating the transverse electromagnetic mode. Although
the background spacetime considered here differs from that
investigated by Holcomb and Tajima~\cite{Hol}, the dielectric
function retains the same conventional plasma form.
However, both the transverse plasma frequency $\omega_{pT}$
and the wave frequency $\omega$ evolve with cosmic expansion.
In the ultrarelativistic regime, the Lorentz boost factor
scales as $\Gamma\propto a^{-1}(t)$, so that both frequencies
exhibit the same redshift dependence, $\propto a^{-1}(t)$.
Consequently, their ratio remains constant, rendering the
dielectric function evaluated along the transverse mode
independent of cosmic time.

\noindent It is worth noting that the positive imaginary prefactor
in Eq.~\eqref{eq:eq47} contrasts with the negative one
appearing in Eq.~(53) of Holcomb and Tajima~\cite{Hol}.
This apparent discrepancy arises from the different
temporal phase conventions adopted in the two wave
solutions. In the present model, we have
\begin{equation}\label{eq:eq49}
\frac{d}{dt}\left(-\frac{\omega_i}{\beta}
e^{-\beta t}\right)
=+\omega_i e^{-\beta t}.
\end{equation}
The positive imaginary prefactor is therefore consistent
with the adopted wave solution and does not alter the
physical dispersion relation.

\noindent Furthermore, Eq.~\eqref{eq:eq46} establishes a relationship
between the transverse plasma frequency $\omega_{pT}$ and
the conventional plasma frequency~\cite{yu}, defined by
$\omega_p^2=4\pi n_0q^2/m_e$, as
\begin{equation}
\omega_{pT}^2=\frac{2\omega_p^2}{\Gamma}.
\end{equation}
The factor of two accounts for the contributions of both
electrons and positrons, while the Lorentz boost factor
$\Gamma$ incorporates the relativistic correction to the
plasma frequency. Finally, using Eq.~\eqref{eq:eq10}, we obtain

\begin{equation}\label{eq:eq50}
i4\pi\bm{J}e^{\beta t}
=\omega_i\bm{E}-c(\bm{k}_i\times\bm{B}).
\end{equation}
Since both the electric and magnetic field amplitudes scale
as $e^{-3\beta t}$, Eq.~\eqref{eq:eq50} yields
$J_T\propto e^{-4\beta t}$. Furthermore, the background
particle number density decreases inversely with the
volume of the universe, i.e., $n\propto e^{-3\beta t}$.
Using $J_T=nev_T$, we obtain
$v_T\propto e^{-\beta t}=a^{-1}(t)$, which agrees
with the inverse scale-factor dependence of the transverse
velocity perturbation in the ultrarelativistic regime
of Holcomb and Tajima~\cite{Hol}.

\noindent Since $\omega_{pT}^2\propto n/\Gamma $ and
$\Gamma \propto a^{-1}(t)$ in this regime, we have
$\omega_{pT}^2\propto a^{-2}(t)$. Consequently, both the
transverse plasma frequency and the wave frequency exhibit
the same cosmological redshift dependence, rendering the
dielectric function independent of cosmic time along the
transverse mode. In contrast, in the nonrelativistic regime,
$\Gamma \simeq 1$, so that
$\omega_{pT}^2\propto a^{-3}(t)$, leading to a
time-dependent dielectric response within the local
dispersion approximation. Thus, the temporal evolution of the dielectric function
$\epsilon(\omega,t)$ depends on the relativistic state of
the plasma. When evaluated along the transverse mode,
it remains constant in the ultrarelativistic regime,
whereas it evolves with cosmic time in the nonrelativistic
regime.

\noindent Using Maxwell's equations together with the wave solution
given by Eq.~\eqref{eq:eq26}, the dispersion relation
for transverse electromagnetic waves is obtained from
Eq.~\eqref{eq:eq47} as
\begin{equation}\label{eq:eq51}
\left(ck_i^2-\frac{\omega_i^2}{c}\epsilon\right)
\bm{E}_T=0.
\end{equation}
For a nontrivial transverse electric field, substitution
of the dielectric function given by Eq.~\eqref{eq:eq48}
into Eq.~\eqref{eq:eq51} yields the dispersion relation
for transverse electromagnetic waves in an exponentially
expanding FRW universe as
\begin{equation}\label{eq:eq52}
c^2k_i^2=\omega_i^2-\omega_{pT}^2(t)e^{2\beta t}.
\end{equation}
The additional term on the right-hand side of
Eq.~(\ref{eq:eq52}) represents the contribution of the
plasma to the propagation of the electromagnetic wave.
Although this term explicitly contains the scale factor
through $e^{2\beta t}=a^2(t)$, its overall evolution is
governed by the time dependence of the plasma frequency,
which depends on the particle number density and the
relativistic properties of the plasma.

 \noindent Introducing the physical wave number
$k=k_i e^{-\beta t}$ and the physical angular frequency
$\omega_T=\omega_i e^{-\beta t}$, Eq.~(\ref{eq:eq52})
may be rewritten as

\begin{equation}\label{eq:eq53}
\omega_T^2 = \omega_{pT}^2(t)+c^2k^2,
\end{equation}
which has the same mathematical form as the conventional
dispersion relation for transverse electromagnetic waves
in a plasma. However, in the present cosmological background,
both the physical wave number and the plasma frequency evolve
with cosmic time. For an ultrarelativistic plasma, the plasma
frequency scales as $\omega_{pT}\propto a^{-1}$, so that the
combination $\omega_{pT}^{2}(t)e^{2\beta t}$ remains constant.
Consequently, the physical wave frequency follows the same
exponential redshift law, $\omega_T\propto e^{-\beta t}$.
In contrast, in the nonrelativistic regime, the plasma
frequency scales as $\omega_{pT}\propto a^{-3/2}$, yielding
$\omega_{pT}^{2}(t)e^{2\beta t}\propto e^{-\beta t}$.
In this regime, the physical wave frequency must be determined
self-consistently from Eq.~(\ref{eq:eq53}), rather than
assuming a purely exponential redshift law.

\noindent These distinct evolutionary behaviours are reflected in the
dielectric properties of the plasma. Although the dielectric
function retains the conventional form,
$\epsilon(\omega,t)=1-\omega_{pT}^{2}(t)/\omega^{2}$,
its cosmological evolution depends on the relativistic state of
the plasma. In the ultrarelativistic regime, the identical
redshift dependence of the plasma frequency and the physical
wave frequency renders their ratio constant, and hence the
dielectric function evaluated along the transverse mode
remains independent of cosmic time. In the nonrelativistic
regime, however, the plasma frequency decreases more rapidly
than the physical wave frequency, resulting in a
time-dependent dielectric response that progressively tends
towards its vacuum value, $\epsilon=1$, within the validity
of the high-frequency approximation.

\noindent Thus, the exponentially expanding FRW background influences
electromagnetic wave propagation through the cosmological
evolution of the physical wave number, wave frequency, and
plasma parameters. The rate of this evolution is governed by the expansion
rate, which is determined by the cosmological constant. The background geometry does not
itself generate a plasma frequency but governs the evolution
of the existing plasma contribution. In the absence of plasma,
i.e., for $\omega_{pT}=0$, Eq.~(\ref{eq:eq53}) reduces to
the conventional vacuum dispersion relation,
$\omega_T^2=c^2k^2$, consistent with the conformal invariance
of Maxwell's equations in four-dimensional FRW space--time.

\subsection{Phase and group velocities of electromagnetic waves}
To further investigate the influence of cosmological expansion
on electromagnetic-wave propagation, we examine the phase
and group velocities of transverse electromagnetic waves
in the plasma. From the dispersion relation, the phase and
group velocities are obtained as

\begin{eqnarray}
v_{\rm ph}&=&\frac{\omega_T}{k}
=c\left(1+\frac{\omega_{pT}^2(t)}{c^2k^2}\right)^{1/2},\label{eq:eq54} \\
v_g&=&\left(\frac{\partial\omega_T}{\partial k}\right)_t
=\frac{c^2k}{\omega_T}
=c\left(1+\frac{\omega_{pT}^2(t)}{c^2k^2}\right)^{-1/2}.\label{eq:eq54a}
\end{eqnarray}
These expressions, obtained within the local dispersion
approximation, may alternatively be expressed in terms of
the dielectric function as

\begin{equation}\label{eq:eq55}
v_{\rm ph}=\frac{c}{\sqrt{\epsilon(\omega_T,t)}},
\qquad
v_g=c\sqrt{\epsilon(\omega_T,t)}.
\end{equation}
Interestingly, within the adopted dispersion framework,
the product of the phase and group velocities remains
independent of cosmic time and satisfies the conventional
plasma relation

\begin{equation}\label{eq:eq56}
v_{\rm ph}v_g=c^2.
\end{equation}
This relation was previously obtained in the context
of conventional plasma dynamics~\cite{mou}. Thus, in the
presence of plasma, the phase velocity exceeds the speed
of light, whereas the group velocity remains subluminal,
consistent with relativistic causality.

Using the relations given by Eqs.~\eqref{eq:eq28} and
\eqref{eq:eq41a}, together with the expression for the
transverse plasma frequency, Eqs.~\eqref{eq:eq54} and
\eqref{eq:eq54a} reduce, respectively, to

\begin{eqnarray}
v_{\rm ph}(t)&=&c\left[1+C\frac{e^{-\beta t}}{\Gamma(t)}\right]^{1/2},\label{eq:eq58}\\
v_g(t)&=&c\left[1+C\frac{e^{-\beta t}}{\Gamma(t)}\right]^{-1/2},\label{eq:eq58a}
\end{eqnarray}
where

\begin{equation}\label{eq:eq60}
C=\frac{8\pi n_i e^2}{m_e c^2k_i^2}
\end{equation}
is a positive dimensionless constant. In the ultrarelativistic
limit, Eqs.~\eqref{eq:eq58} and \eqref{eq:eq58a} reduce,
respectively, to

\begin{equation}\label{eq:eq61}
v_{\rm ph}=c\left(1+\frac{C}{\Gamma_i}\right)^{1/2},
\qquad
v_g=c\left(1+\frac{C}{\Gamma_i}\right)^{-1/2}.
\end{equation}
Thus, both velocities remain independent of cosmic time,
consistent with the time independence of the dielectric
function along the transverse mode. In contrast, in the nonrelativistic regime,
$\Gamma \simeq 1$, and the corresponding velocities
become

\begin{equation}\label{eq:eq63}
v_{\rm ph}(t)=c\left(1+Ce^{-\beta t}\right)^{1/2},
\qquad
v_g(t)=c\left(1+Ce^{-\beta t}\right)^{-1/2}.
\end{equation}
It follows directly that

\begin{equation}\label{eq:eq65}
\frac{dv_{\rm ph}}{dt}<0,\qquad
\frac{dv_g}{dt}>0.
\end{equation}
Hence, the phase velocity decreases while the group velocity
increases with cosmic time, both formally approaching $c$
as the relative plasma contribution to the dispersion
relation diminishes.

\noindent These results reveal contrasting behaviours of electromagnetic
wave propagation in the two regimes. While both phase and
group velocities remain constant in the ultrarelativistic
regime, they evolve towards their vacuum values in the
nonrelativistic regime. For fixed initial plasma parameters,
a larger positive cosmological constant leads to a more
rapid approach towards vacuum propagation.

\noindent Thus, although the phase and group velocities retain their
conventional plasma forms, their temporal evolution is
governed by cosmic expansion through changes in the physical
wave number, particle number density and relativistic state
of the plasma. The results obtained in the nonrelativistic
regime, including their asymptotic limits, should, however,
be interpreted within the validity of the local high-frequency
approximation rather than as direct consequences of the
exact ultrarelativistic wave solution.

\section{ Concluding remarks}
In the present work, electromagnetic-wave propagation has
been investigated in an exponentially expanding FRW universe
with a positive cosmological constant using the $(3+1)$
formalism. An exact solution of the source-free wave equation
has been obtained in terms of Hankel functions of order $1/2$.
The electric-field amplitude in the adopted formulation
decreases as $a^{-3}(t)$, while the instantaneous frequency
redshifts as $a^{-1}(t)$, reflecting the influence of cosmic
expansion.

\noindent The analysis of the propagation distance reveals that the
comoving distance approaches a finite limiting value, whereas
the proper radius of an outgoing wavefront increases
exponentially. Interestingly, the proper distance associated
with a particular ingoing null characteristic coincides with
the constant cosmological event horizon, $R_{\rm eh}=c/\beta$,
reflecting the causal structure of de Sitter spacetime.

\noindent In the presence of plasma, the dielectric function and
dispersion relation retain their conventional forms, in
agreement with the results of Holcomb and Tajima~\cite{Hol}.
Their temporal evolution, however, is governed by cosmic
expansion and the relativistic state of the plasma.
In the ultrarelativistic regime, the dielectric function
evaluated along the transverse mode, as well as the phase
and group velocities, remains independent of cosmic time.
In contrast, within the local dispersion approximation,
the phase velocity decreases while the group velocity
increases in the nonrelativistic regime, both formally
approaching $c$ as the universe expands. Remarkably, the relation $v_{\rm ph}v_g=c^2$, as previously
obtained by Mourou et al.~\cite{mou}, holds in both regimes
within the adopted dispersion framework.

\noindent The positive cosmological constant governs the rate of
evolution of these physical quantities through the cosmic
expansion rate. The present analysis thus establishes a
connection between the dielectric response of plasma and
accelerated cosmic expansion without introducing an
additional plasma-like contribution arising from the
background geometry.

\noindent The investigation is restricted to a linearised plasma
on a prescribed cosmological background, neglecting its
gravitational backreaction. A more general treatment of
the transition from the ultrarelativistic to the
nonrelativistic regime, including the corresponding
modification of the electromagnetic-wave solution,
may constitute an interesting direction for future work.

\end{document}